\pdfoutput=1
\documentclass[10pt,twocolumn]{article}
\usepackage[letterpaper,margin=0.75in,columnsep=0.33in]{geometry}
\usepackage[T1]{fontenc}
\usepackage[utf8]{inputenc}
\usepackage{times}
\usepackage{microtype}
\usepackage{textcomp}
\usepackage{amsmath,amssymb}
\usepackage{graphicx}
\usepackage{booktabs}
\usepackage{capt-of}
\usepackage{xcolor}
\usepackage{tikz}
\usetikzlibrary{patterns}
\PassOptionsToPackage{hyphens}{url}
\usepackage[hidelinks]{hyperref}

\newcommand{\dualcol}{DualCol~TP}
\newcommand{\megamoe}{MegaMoE}

\title{Dual-Column Tensor Parallelism for MoE Inference}
\author{%
  Guancheng Du\textsuperscript{1}\thanks{Correspondence to: \texttt{dgc24@mails.tsinghua.edu.cn}}\quad
  Qize Yang\textsuperscript{1}\quad
  Yuqing Yang\textsuperscript{1}\quad
  Fangcheng Tang\textsuperscript{2}\quad
  Jie Hu\textsuperscript{3}\\[2pt]
  \textsuperscript{1}Tsinghua University \quad
  \textsuperscript{2}Beijing Jiaotong University \quad
  \textsuperscript{3}Peking University}
\date{}

\usepackage{balance}
\usepackage{atbegshi}
\makeatletter
\newcommand{\lastpagenumber}{0}
\AtEndDocument{\clearpage\immediate\write\@auxout{\string\gdef\string\lastpagenumber{\the\numexpr\c@page-1\relax}}}
\AtBeginShipout{\ifnum\numexpr\c@page+1\relax=\lastpagenumber\relax\balance\fi}
\makeatother

\begin{document}
\maketitle

\definecolor{symgreen}{HTML}{1BAF7A}
\definecolor{symmid}{HTML}{E59A1A}
\definecolor{symred}{HTML}{DC4C41}
\DeclareRobustCommand{\symgood}{%
  \tikz[baseline=-0.55ex]{%
    \fill[symgreen] (0,0) circle (4.3pt);
    \draw[white,line width=1.15pt,line cap=round,line join=round] (-2.0pt,-0.1pt) -- (-0.4pt,-1.7pt) -- (2.2pt,1.7pt);
  }%
}
\DeclareRobustCommand{\symmid}{%
  \tikz[baseline=-0.55ex]{%
    \fill[symmid] (0,0) circle (4.3pt);
    \draw[white,line width=1.1pt] (0,0) circle (2.1pt);
  }%
}
\DeclareRobustCommand{\symbad}{%
  \tikz[baseline=-0.55ex]{%
    \fill[symred] (0,0) circle (4.3pt);
    \draw[white,line width=1.15pt,line cap=round] (-1.6pt,-1.6pt) -- (1.6pt,1.6pt) (-1.6pt,1.6pt) -- (1.6pt,-1.6pt);
  }%
}

\suppressfloats[t]
\begin{figure}[t]
\centering
\begingroup
\small
\setlength{\tabcolsep}{4.5pt}
\renewcommand{\arraystretch}{1.25}
\begin{tabular}{@{}lccc@{}}
\toprule
Layout & \shortstack{Compute-comm.\\overlap} & \shortstack{Inherently\\load balanced} & \shortstack{GEMM\\efficiency} \\
\midrule
EP         & \symmid  & \symbad  & \symgood \\
Classic TP & \symgood & \symgood & \symbad  \\
\textbf{\dualcol{}} & \symgood & \symgood & \symmid  \\
\bottomrule
\end{tabular}
\captionof{table}{Comparison of parallel layouts for MoE inference.}
\label{tab:headline}
\endgroup

\vspace{10pt}

\includegraphics[width=\columnwidth]{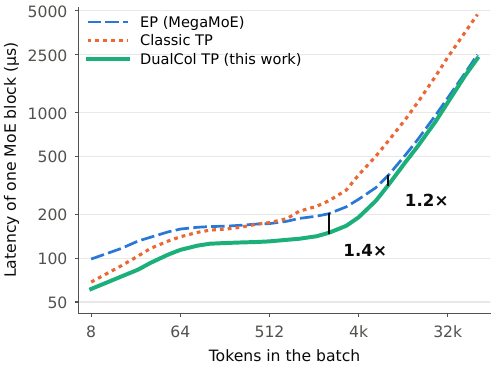}
\caption{Latency of one MoE layer against batch size for the three parallel layouts.
Evaluated on eight Blackwell GPUs under the HY4 configuration (hidden dimension 6144, intermediate dimension 2048, 256 experts with top-8 routing, and NVFP4 weights and activations).
EP uses DeepGEMM's \megamoe{} kernel (\texttt{nv\_dev} branch) and classic TP uses TensorRT-LLM kernels.}
\label{fig:headline}
\end{figure}

\begin{abstract}
Mixture-of-experts (MoE) layers account for a substantial fraction of large language model (LLM) inference latency and are distributed across multiple GPUs. Existing deployments typically partition MoE weights using either tensor parallelism (TP) for small batches or expert parallelism (EP) for larger batches, each trading off GEMM efficiency, load balance, or communication overlap. We present \dualcol{}, a tensor-parallel layout that partitions both the up- and down-projections along their output (column) dimensions. It preserves the full contraction dimension of both projections to sustain high GEMM efficiency, places communication where it can overlap with computation, and is inherently load-balanced.
Under the HY4 inference configuration with FP4 weights and activations, \dualcol{} performs strongly across batch sizes in decode, running the MoE layer up to 1.4$\times$ faster than a reference EP implementation and up to 2.0$\times$ faster than classic TP, yielding up to 1.11$\times$ higher end-to-end decode throughput than the EP baseline. Together, these results make \dualcol{} a strong alternative to both EP and classic TP for MoE inference.
\end{abstract}

\section{Introduction}
\label{sec:intro}

Mixture-of-experts (MoE) layers are a core component of modern large language models (LLMs). An MoE layer comprises a set of feed-forward networks, called experts, and a router dispatches each token to a small subset of these experts. Each expert maps tokens into an intermediate dimension via an up-projection and back to the hidden dimension via a down-projection. Since MoE layers account for the majority of a model's weights~\cite{deepseekv3,qwen3} and a substantial fraction of its inference time~\cite{wang2025characterization}, efficient MoE execution is critical to high-performance LLM inference.

Serving a large MoE layer requires multiple GPUs to hold its weights and sustain sufficient throughput. The partitioning of expert weights across GPUs, which we call the \emph{parallel layout}, shapes both computation and communication: it determines which portions of expert projections each GPU computes, and which tokens or activations must be exchanged between GPUs. These choices govern the resulting GEMM shapes (and thus GEMM efficiency), as well as the volume of transfers and how effectively communication can be overlapped with computation.

\begin{figure*}[t]
\centering
\includegraphics[width=0.92\textwidth]{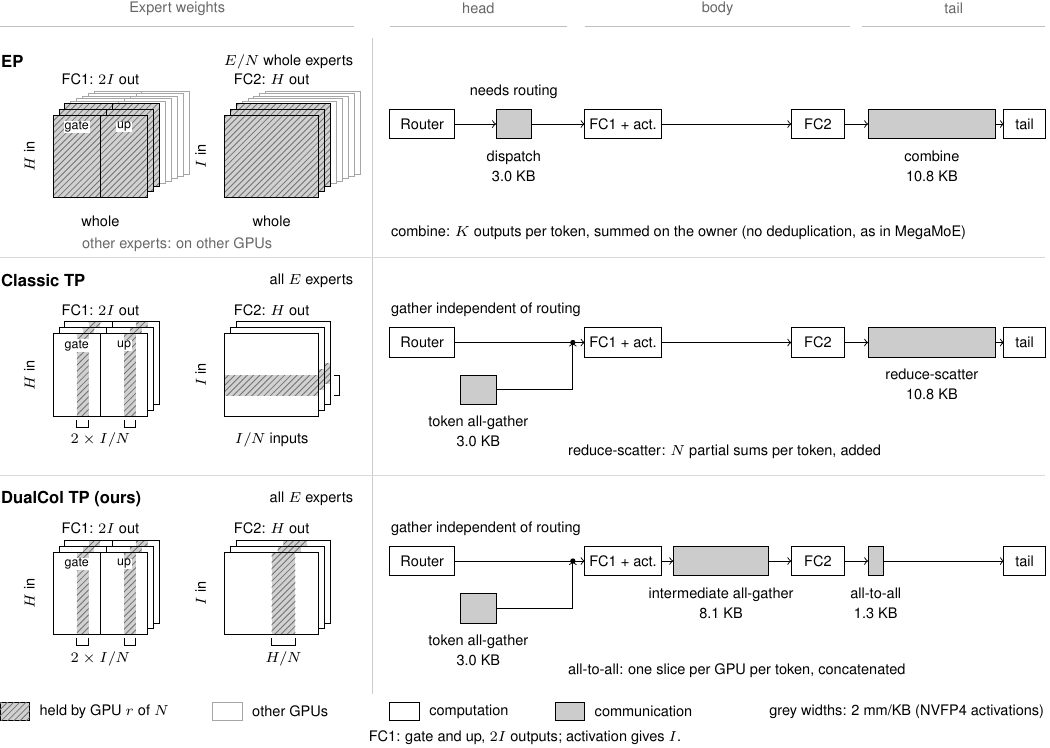}
\caption{The three layouts of an MoE layer.
Left: expert weights held by one of $N$ GPUs, where FC1 comprises a gate and an up projection.
Right: operations on the routed experts in execution order, drawn without overlap.
Gray boxes represent transfers, with widths proportional to the bytes received per GPU and per token for $H = 6144$, $I = 2048$, $K = N = 8$, NVFP4 activations, and 16-bit outputs.
The shared expert is omitted, and EP is drawn as in \megamoe{}, which transfers every (token, expert) pair separately without deduplication.
Partition fractions are schematic.}
\label{fig:schemes}
\end{figure*}

Two parallel layouts are in common use (Table~\ref{tab:headline}):
\begin{itemize}
\item \emph{Expert parallelism} (EP) assigns each GPU a subset of complete experts. Tokens are dispatched to the ranks holding their selected experts, processed locally, and combined back to their originating ranks. Computationally, uneven token distribution across experts creates load imbalance across ranks, leaving heavily loaded GPUs as stragglers~\cite{fastermoe,ultraep,megaflux}. On the communication side, the data-dependent, irregular all-to-all pattern is difficult to overlap with computation effectively~\cite{moehub}.
\item \emph{Tensor parallelism} (TP)~\cite{megatron} partitions every expert across all GPUs. Tokens are all-gathered across ranks, processed in parallel, and the partial outputs are all-reduced to produce the final outputs. However, classic TP partitions the down-projection along the already-small intermediate dimension. This leaves the GEMM with a short contraction dimension, reducing operational intensity and degrading GEMM efficiency.
\end{itemize}

These limitations motivate a key question: \textit{can a tensor-parallel layout retain TP's inherent load balance and regular communication pattern, while achieving high GEMM efficiency?}

We present \dualcol{}, a novel tensor-parallel (TP) layout that partitions both the up- and down-projections along their output (column) dimensions, so the down-projection contracts over the full intermediate width. In place of classic TP's costly all-reduce, \dualcol{} uses an all-gather on the intermediate activations, followed by a lightweight all-to-all that transfers each output slice only once. Under low GEMM precision and for most modern MoE shapes, where the intermediate dimension is much smaller than the hidden dimension, this all-gather can be effectively overlapped with computation.

Under the HY4~\cite{hy4} inference configuration with FP4 weights and activations, \dualcol{} performs strongly across a wide range of batch sizes (Figure~\ref{fig:headline}). Its MoE layer runs up to 1.4$\times$ faster than a reference EP implementation and up to 2.0$\times$ faster than classic TP, yielding up to 1.11$\times$ higher end-to-end decode throughput than the EP baseline.

\textbf{Paper organization.} We begin by contrasting EP, classic TP, and \dualcol{} on a complete MoE layer in \S\ref{sec:layouts}. Section~\ref{sec:method} presents \dualcol{}'s design: \S\ref{sec:placement} shows how weight partitioning restores high GEMM efficiency, \S\ref{sec:hiding} analyzes communication overlap and its bandwidth limits, and \S\ref{sec:scope} details kernel fusion and co-scheduling across the MoE layer. Section~\ref{sec:eval} evaluates \dualcol{} at the MoE layer level and end-to-end in vLLM. Finally, \S\ref{sec:discussion} discusses applicability and extensions, \S\ref{sec:related} reviews related work, and \S\ref{sec:conclusion} concludes.

\section{Three Parallel Layouts for MoE}
\label{sec:block}
\label{sec:layouts}

Figure~\ref{fig:schemes} compares the three parallel layouts on a complete MoE layer. A router first scores each token against all $E$ experts and selects the top $K$, so a batch of $M$ tokens produces $MK$ (token, expert) pairs. Each selected expert executes two GEMM stages: FC1 applies a gate projection and an up-projection from hidden dimension $H$ to intermediate dimension $I$, followed by a gated activation producing an intermediate tensor of width $I$, and FC2 applies the down-projection from $I$ back to $H$. The $K$ expert outputs for each token are then combined via a router-weighted sum. Typically, a shared expert processes every token regardless of routing.

In all three layouts, each of the $N$ GPUs begins with $M/N$ tokens and holds the corresponding outputs at the end.
The layouts differ in how expert weights are partitioned across GPUs and, consequently, which activations must be exchanged.

\textbf{Expert parallelism (EP)~\cite{shazeer2017moe,gshard}.}
EP assigns each GPU $E/N$ complete experts.
Tokens are dispatched to the GPUs owning their selected experts, processed locally through FC1 and FC2, and combined back on their originating GPUs where the $K$ expert outputs are summed.
Because dispatch depends on the routing decisions, it starts only after the router completes in our EP baseline.

\textbf{Classic tensor parallelism (TP)~\cite{megatron}.}
Classic TP partitions every expert across all $N$ GPUs.
FC1 is partitioned along its output dimension, so GPU $r$ computes $I/N$ intermediate columns for every (token, expert) pair.
FC2 is partitioned along its contraction (input) dimension, so the FC2 in GPU $r$ directly consumes the columns it produced in FC1 without intermediate communication.
All communication therefore occurs at the MoE layer boundaries: a routing-independent token all-gather, and a reduce-scatter at exit that sums the $N$ partial outputs of each token and delivers the result back to its originating GPU.

\textbf{\dualcol{}.}\label{sec:dualcol}
\dualcol{} retains the token all-gather and FC1 partitioning of classic TP, while partitioning FC2 along its output (column) dimension as well.
FC1 produces $I/N$ intermediate columns per GPU, and an intermediate all-gather supplies every GPU with the complete intermediate activations for every (token, expert) pair.
After FC2 computes the $H/N$ output columns per GPU, each GPU computes the router-weighted sum over the $K$ experts for its $H/N$ output slice and sends each token's slice to its originating GPU via an all-to-all, where the originating GPU simply concatenates the $N$ slices.

Unless stated otherwise, all MoE-layer measurements in this paper use eight NVIDIA Blackwell GPUs in one NVLink domain under the HY4~\cite{hy4} configuration: $H = 6144$, $I = 2048$, $E = 256$, $K = 8$, with NVFP4~\cite{nvfp4paper} weights and activations for routed experts (Appendix~\ref{sec:app-setup}).

\section{Dual-Column Tensor Parallelism}
\label{sec:method}

\subsection{Weight Partitioning for Efficient GEMMs}
\label{sec:placement}

The first design choice concerns the GEMM shapes assigned to each GPU. Although all three layouts perform identical total FLOPs, they produce different per-GPU GEMM dimensions that strongly affect hardware utilization.

Each (token, expert) pair corresponds to one row of the GEMM. Under balanced routing, an EP GPU executes $1/N$ of the pairs at full width: FC1 contracts over $H$ with $2I$ outputs (gate and up), and FC2 contracts over $I$ with $H$ outputs. Under both TP layouts, each GPU participates in every pair at reduced width. Their FC1 shapes are identical, contracting over $H$ with $2I/N$ outputs, but their FC2 shapes differ: classic TP contracts over only $I/N$ while writing all $H$ outputs, whereas \dualcol{} contracts over the full $I$ while writing $H/N$ outputs.

\begin{figure}[t]
\centering
\includegraphics[width=\columnwidth]{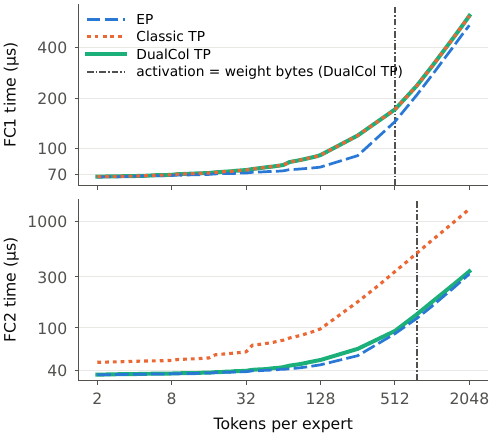}
\caption{Per-GPU grouped GEMM latency under each layout for FC1 (top) and FC2 (bottom) versus tokens per expert, measured on one Blackwell GPU using NVFP4 kernels under the HY4 configuration ($H = 6144$, $I = 2048$, $E = 256$, $N = 8$, balanced routing, Appendix~\ref{sec:app-shapes}). Vertical dashed lines mark where \dualcol{}'s activation and weight memory traffic are equal.}
\label{fig:kernels}
\end{figure}

To isolate the impact of GEMM shapes, we benchmark the grouped GEMM latency, executed by one GPU under each layout without communication (Figure~\ref{fig:kernels}): 32 full experts for EP versus 256 partitioned experts for the TP layouts. Assuming perfectly balanced routing, each expert receives $r = MK/E$ tokens. For $E = 256$ and $K = 8$, $r$ tokens per expert corresponds to a batch of $32r$ tokens.
We evaluate open-source TensorRT-LLM~\cite{trtllm} NVFP4 kernels invoked through FlashInfer~\cite{flashinfer}.
Because all layouts perform identical total FLOPs, higher latency corresponds directly to lower throughput.

\textbf{Substantially faster FC2 than classic TP.}
Classic TP's FC2 starts at 76\% of EP throughput at $r = 2$ and drops to 24\% at $r \ge 1024$.
Partitioning FC2 along the contraction dimension leaves a short main loop ($I/N$) while still writing all $H$ outputs per row ($N\times$ more output traffic per GPU), which reduces operational intensity across all batch sizes and inherently constrain GEMM utilization especially on Blackwell GPUs. By preserving the full contraction dimension $I$, \dualcol{}'s FC2 runs nearly $4\times$ faster than classic TP at large token counts.

\textbf{Modest overhead relative to EP.}
A \dualcol{} GPU stores the same weight bytes as an EP GPU, but processes all $MK$ rows and therefore reads $N\times$ as many activation bytes. The throughput gap between \dualcol{} and EP tracks this additional memory traffic in both FC1 and FC2.
At small token counts per expert ($r \le 16$), weight reads dominate memory traffic and \dualcol{} stays within 2\% of EP throughput.
At large token counts, compute dominates and \dualcol{} recovers to 88 to 89\% of EP throughput in FC1 and 91 to 94\% in FC2.
The gap is widest at moderate token counts, reaching 76\% in FC1 and 86\% in FC2 at $r = 256$, near the crossover where \dualcol{}'s activation and weight traffic balance ($r = 512$ for FC1 and $r = 768$ for FC2, marked in Figure~\ref{fig:kernels}).

Consequently, \dualcol{} does not win on isolated GEMMs: relative to EP, its GEMM throughput is 6--12\% lower at large token counts, and its FC1 throughput is up to 24\% lower at moderate token counts. \dualcol{} accepts this penalty by design and recovers it at the level of the whole MoE block, by hiding communication behind computation (\S\ref{sec:hiding}) and by fusing and co-scheduling kernels (\S\ref{sec:scope}).

\subsection{Overlapping Communication}
\label{sec:hiding}
\label{sec:precision}

\begin{figure}[t]
\centering
\includegraphics[width=\columnwidth]{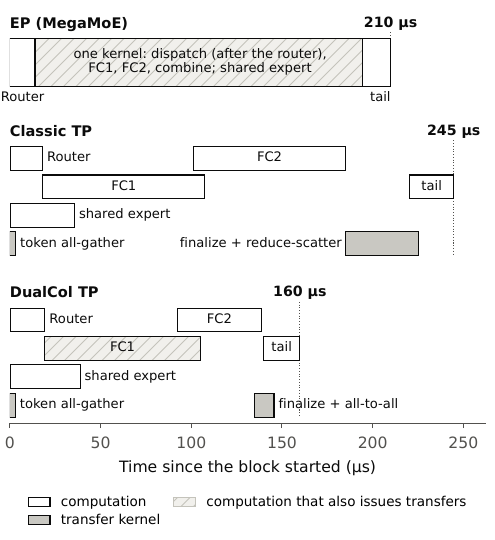}
\caption{Per-kernel lifetimes in one MoE layer at 2048 tokens on one of eight Blackwell GPUs (HY4 configuration, NVFP4 experts, drawn to scale).
Each bar spans launch to completion, including wait time, and the router, shared expert, and tail bars aggregate multiple kernels.
Gray bars denote dedicated transfer kernels (the final transfers also compute the router-weighted sum over $K$ experts), while hatched bars denote compute kernels that issue transfers.
In EP, dispatch runs inside \megamoe{} after the router (whose bar includes input staging).
\dualcol{} is plotted with separate FC1 and FC2 kernels, whereas fusing them (Figure~\ref{fig:headline}) lowers latency to 149\,\textmu s.}
\label{fig:timeline}
\end{figure}

The second design choice concerns where communication occurs within the MoE layer.
Preserving FC2's contraction dimension yields three transfers in \dualcol{}: a token all-gather at the head, an intermediate all-gather between FC1 and FC2 (body), and a lightweight all-to-all at the tail (Figure~\ref{fig:schemes}).
These transfers carry substantial data: at our measured 0.7\,TB/s NVLink receive rate (Appendix~\ref{sec:app-setup}), an 8192-token batch requires 145\,\textmu s of total link time per GPU in a $\sim$320\,\textmu s MoE layer.
However, the latency depends not on raw transfer volume, but on \emph{exposed} communication~\cite{rashidi2021ace,lancet}, the portion for which computation stalls.
Figure~\ref{fig:timeline} compares the kernel execution timelines across all three layouts.

\textbf{Head: token all-gather.}
Crucially, the token all-gather does not depend on routing, so it starts immediately at MoE entry. Concurrently, the router runs on a dedicated SM partition (green context), while the shared expert runs on the remaining SMs.
Routed expert computation begins once both routing decisions and gathered tokens arrive.
At 2048 tokens, the all-gather finishes in 3\,\textmu s, completely hidden behind the 19\,\textmu s router (Figure~\ref{fig:timeline}).
In contrast, EP's dispatch depends on routing and must run after the router, leading to exposed communication.

\textbf{Body: intermediate all-gather.}
FC1 computes intermediate activations tile by tile and multicasts each completed tile immediately to all peers. Each GPU continues processing its remaining FC1 tiles while stores are in flight, and launches FC2 on tile groups that all GPUs have completed. Thus, the intermediate all-gather is overlapped with both FC1 and FC2.

\begin{table}[t]
\centering
\small
\setlength{\tabcolsep}{5pt}
\begin{tabular}{@{}rrrrr@{}}
\toprule
 & \multicolumn{3}{c}{FC1 + FC2 latency (\textmu s)} & Link time \\
\cmidrule(lr){2-4}
Tokens & With transfer & Local baseline & Exposed & (\textmu s) \\
\midrule
512  & 100.2 & 99.8  & $+0.4$ & 6 \\
1024 & 104.0 & 103.4 & $+0.6$ & 12 \\
2048 & 110.5 & 111.6 & $-1.1$ & 24 \\
4096 & 131.1 & 128.0 & $+3.1$ & 47 \\
8192 & 202.6 & 198.9 & $+3.6$ & 94 \\
\bottomrule
\end{tabular}
\caption{Combined FC1 and FC2 latency in \dualcol{} with the intermediate all-gather versus a local baseline (identical kernels with local buffers), measured on eight Blackwell GPUs with NVFP4 experts (shared expert omitted) using 0.7\,TB/s for link time.}
\label{tab:middle}
\end{table}

We measure exposed communication via a local baseline ablation, where we redirect every remote (multicast) memory pointer to a local buffer with identical shape, leaving all other code unchanged (Appendix~\ref{sec:app-local}). The latency difference is within $\sim$1\,\textmu s up to 2048 tokens and 3 to 4\,\textmu s at 4096 and 8192 tokens ($\sim$2\% of FC1 + FC2 latency), despite 94\,\textmu s of the all-gather link time at 8192 tokens.

\textbf{Tail: final all-to-all.} Unlike the reduce-scatter of classic TP, the final all-to-all of \dualcol{} transfers each output value only once. We fuse it into the finalize kernel: for each token, a GPU reads the $K$ rows of its local FC2 output slice, computes their router-weighted sum, and writes the result directly to the token's originating GPU. Because HBM reads and NVLink writes proceed concurrently, with $(N-1)/N$ of writes traversing NVLink, communication is hidden whenever $K/B_\mathrm{mem} \geq \frac{N-1}{N} /B$, where $B_\mathrm{mem}$ and $B$ denote HBM and NVLink bandwidths. For $N = 8$, this threshold $\frac{N-1}{N} B_{\mathrm{mem}} /B$ is 7.5 using nominal Blackwell bandwidths (7.7 and 0.9\,TB/s) and 7.4 using measured rates (5.9 and 0.7\,TB/s, Appendix~\ref{sec:app-setup}).
Both lie below $K = 8$, so the transfer is largely hidden behind the memory-bound weighted-sum reduction.
At 2048 tokens, finalize + all-to-all takes 11\,\textmu s compared with 40\,\textmu s for classic TP's finalize + reduce-scatter.

\begin{figure}[t]
\centering
\includegraphics[width=\columnwidth]{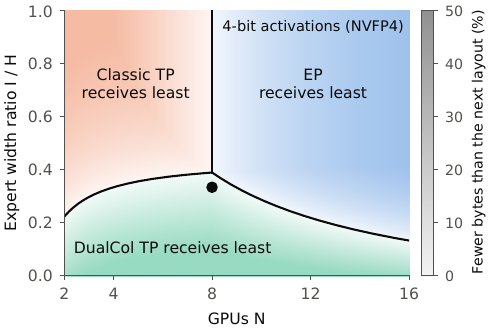}
\caption{Layout minimizing received bytes per GPU versus GPU count $N$ and expert width ratio $I/H$ for NVFP4 activations and $K = 8$ (Appendix~\ref{sec:app-volume}).
EP is counted without deduplication (\megamoe{}).
Shading shows savings over the next-best layout, and the dot marks HY4 ($N = 8$, $I/H = 1/3$).}
\label{fig:phase}
\end{figure}

\textbf{Overlapping the intermediate all-gather.}
The intermediate all-gather accounts for 65\% of the bytes received by a \dualcol{} GPU.
Boundary transfers typically remain exposed at one end (dispatch before FC1 starts, combine after FC2 finishes), whereas an intermediate transfer sits between two compute-heavy GEMMs that cover both its start and end.
Across the full MoE layer, exposed communication adds only 5\,\textmu s at 4096 tokens and 11\,\textmu s at 8192 tokens (Table~\ref{tab:decomp}), out of 73 and 145\,\textmu s of total link time.

\begin{figure}[t]
\centering
\includegraphics[width=\columnwidth]{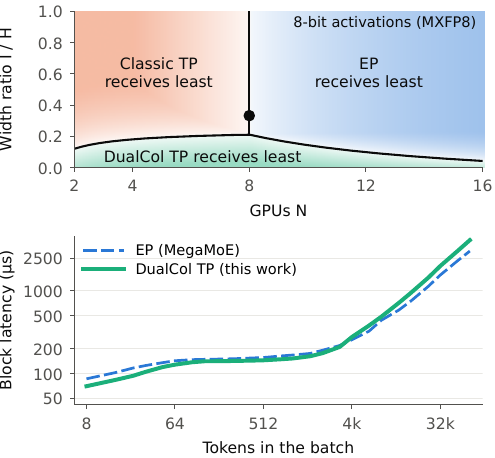}
\caption{Received communication volume and MoE latency with 8-bit activations (MXFP8).
Top: layout minimizing received bytes per GPU versus $N$ and $I/H$ ($K = 8$), where the dot marks HY4 outside \dualcol{}'s minimum-volume region.
Bottom: MoE latency versus batch size for EP (\megamoe{}) and \dualcol{} on eight Blackwell GPUs with 4-bit weights (HY4 configuration, classic TP omitted).}
\label{fig:phase8}
\label{fig:headline8}
\end{figure}

\textbf{When is the intermediate all-gather overlapped?}
Under the HY4 configuration with NVFP4 activations~\cite{nvfp4paper}, a \dualcol{} GPU receives 12.4\,KB per token (3.0\,KB head, 8.1\,KB body, 1.3\,KB tail), compared with 13.8\,KB for classic TP and un-deduplicated EP (\megamoe{}).
However, lower volume is not guaranteed in general: the intermediate all-gather grows with GPU count $N$, the intermediate dimension $I$, and activation precision (Figure~\ref{fig:phase}).
With 8-bit activations (MXFP8~\cite{ocpmx}), the same shape receives 21.7\,KB per token under \dualcol{} versus 16.3\,KB under EP and classic TP (Figure~\ref{fig:phase8}, top).
Even so, \dualcol{} remains 1.04 to 1.24$\times$ faster than EP up to $\sim$3000 tokens (Figure~\ref{fig:phase8}, bottom), before EP becomes up to 1.4$\times$ faster at 65{,}536 tokens due to \dualcol{}'s modest GEMM overhead (\S\ref{sec:placement}) and larger communication volume.

A roofline-style bound~\cite{roofline} captures when the intermediate all-gather can be hidden (Appendix~\ref{sec:app-roofline}).
The transfer fits within FC1 + FC2 execution only while aggregate GEMM throughput satisfies $P \leq P_\mathrm{max} = 6HB/((N-1)a)$, where $B$ is NVLink receive bandwidth and $a$ is bytes per activation value (independent of $K$, $I$, and batch size).
For $N = 8$ and $B = 0.7$\,TB/s, $P_\mathrm{max}$ is 6.6\,PFLOP/s for NVFP4 and 3.6\,PFLOP/s for MXFP8, providing roughly 20\% headroom over the peak 5.2 and 2.8\,PFLOP/s achieved (\S\ref{sec:placement}, Table~\ref{tab:shapes-a8}).
Because $P_\mathrm{max} \propto 1/(N-1)$, this margin vanishes around $N \approx 10$ GPUs at fixed link bandwidth.

\begin{figure*}[t]
\centering
\includegraphics[width=0.86\textwidth]{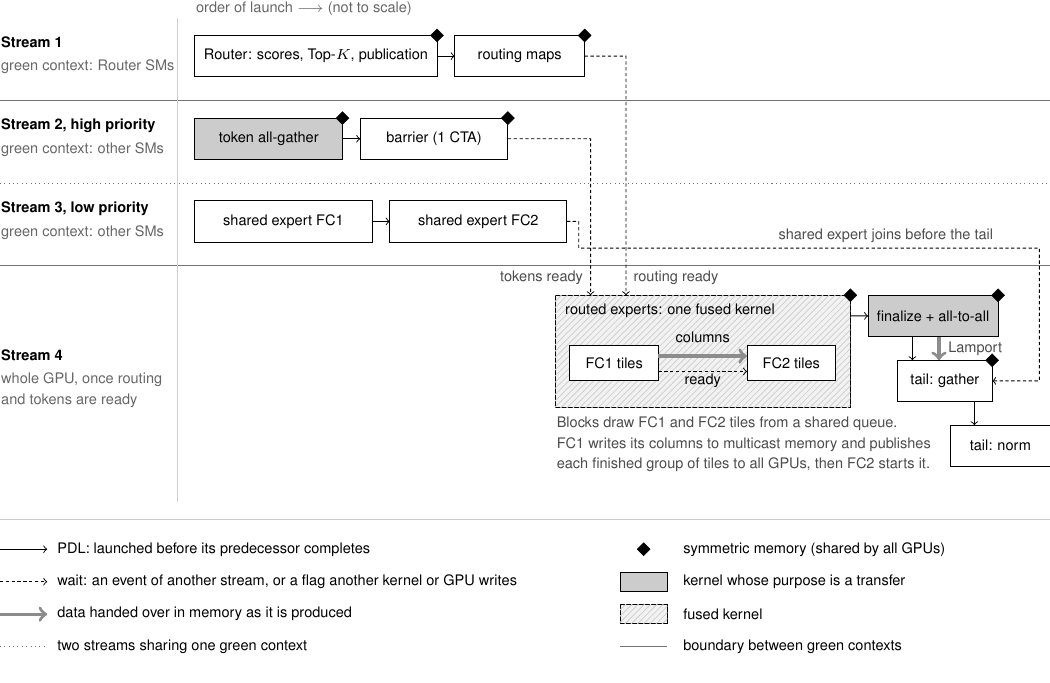}
\caption{Execution graph of one \dualcol{} MoE layer on a single GPU. Each row represents a CUDA stream, with streams 2 and 3 sharing a green context (SM partition) and stream 4 using the full GPU once routing and tokens are ready. CTAs denote thread blocks, and widths and positions are only schematic.}
\label{fig:compose}
\end{figure*}

Therefore, \dualcol{} does not simply rely on transferring fewer bytes in general. By placing its primary transfer between FC1 and FC2, it overlaps most communication with computation, keeping exposed latency to a few percent for moderate GPU counts and compact activations.

\subsection{Kernel Fusion and Co-Scheduling}
\label{sec:scope}

Realizing \dualcol{}'s overlap in practice requires optimizing the MoE layer as a whole (the router, shared expert, routed experts FC1 and FC2, inter-GPU transfers, and the tail kernels that assemble the output). Figure~\ref{fig:compose} shows the resulting execution graph for a 2048-token batch, where ten kernels reside on four CUDA streams. We describe the techniques that coordinate these kernels below. Implementation details and numerical invariants are in Appendix~\ref{sec:app-impl}.

\textbf{Fused persistent FC1 and FC2 kernel.}
FC1 and FC2 operate on the same blocks of tokens routed to the same expert, so both can use one thread-block (CTA) shape, register budget, and shared-memory layout. For fine-grained computation-communication overlap, we fuse them into a single persistent kernel in which each CTA repeatedly pulls its next tile from a shared work queue that includes both FC1 and FC2 tiles. To amortize the cost of cross-GPU synchronization, FC1 signals completion once per group of tiles rather than once per tile.
In FC2, only the warps that load activations wait on peer flags; the warps that load weights proceed in the meantime, so weight loading overlaps the wait.

\textbf{Multi-stream execution with green contexts.}
The router, token all-gather, shared expert, and routed experts each run on their own CUDA stream, with CUDA events enforcing the dependencies between them. Because the router runs concurrently with the token all-gather and the shared expert, we use CUDA green contexts~\cite{cudagreenctx} to split the GPU's streaming multiprocessors (SMs) into partitions. The routed-expert kernel is not confined to any partition; it can use all SMs once routing completes, and it acquires SMs as the concurrent kernels release them.

\begin{figure}[t]
\centering
\includegraphics[width=\columnwidth]{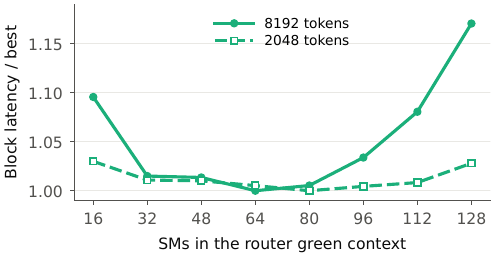}
\caption{\dualcol{} MoE latency versus the number of SMs assigned to the router's green context, normalized to the minimum latency at each batch size (313\,\textmu s at 8192 tokens and 150\,\textmu s at 2048 tokens).
The remaining SMs serve the token all-gather and shared expert.
Median of four runs on eight Blackwell GPUs with fused FC1 and FC2.}
\label{fig:sweep}
\end{figure}

We carefully tune the router's partition size to trade routing latency against shared-expert throughput. Too few SMs delay routing and therefore the routed experts, while too many slow the shared expert. Figure~\ref{fig:sweep} quantifies this trade-off: at 8192 tokens, a 64-SM router partition minimizes MoE latency, whereas 16 and 128 SMs increase it by 10\% and 17\%.

\begin{figure}[t]
\centering
\includegraphics{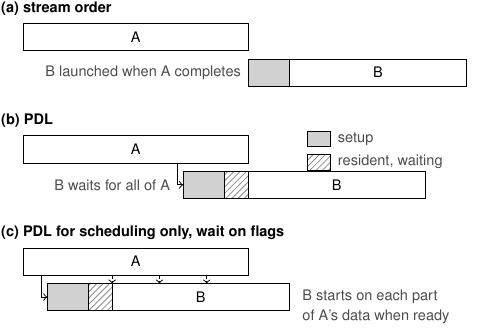}
\caption{Three ways to chain consecutive kernels A and B on one stream (schematic):
(a) sequential launch, where B launches only after A completes;
(b) standard PDL, where B launches while A is still running but waits for A to complete before using A's results; and
(c) decoupled PDL, where A releases B as soon as A starts and B waits only on fine-grained data-ready flags, never on A's completion.}
\label{fig:pdl}
\end{figure}

\textbf{Decoupled scheduling with PDL.}
Programmatic dependent launch (PDL)~\cite{cudapdl} allows a kernel B to launch before the preceding kernel A on the same stream has finished.
In standard use (Figure~\ref{fig:pdl}b), A issues a release signal (\texttt{launch\_dependents}) so that B's launch and setup overlap A's execution, but B then executes a completion wait (\texttt{griddepcontrol.wait}) that blocks until A has finished and its writes are visible.
We decouple these two roles (Figure~\ref{fig:pdl}c) by having A issue the release signal at its very start and B omit the completion wait.
PDL then serves purely as a scheduling mechanism, letting A and B execute concurrently on one stream. B waits only for the specific data it consumes via fine-grained flags or mailboxes that A writes (cf.~\cite{rubinarch}), without a global completion wait.

\textbf{Lamport mailboxes for fine-grained communication.}
For small, frequent handoffs like routing packets and finalized output slices, producers write the payload directly into a mailbox in the consumer's HBM, using Lamport-style signaling~\cite{lamport1983specifying,trtllmlamport}. Every mailbox slot is pre-filled with a sentinel value (e.g., \texttt{-0.0}), and the consumer polls a slot until the sentinel is replaced. The payload's arrival is therefore itself the readiness signal, which eliminates the expensive memory fence or a separate flag write.

Because a slot must be reset to the sentinel before it can be reused, we rotate among three mailbox buffers across consecutive MoE calls. The current MoE layer writes into one buffer, peers that lag by one layer may still be reading the previous layer's buffer, and the buffer from two layers earlier, which no GPU can still be reading, is reset to the sentinel. This rotation lets consecutive MoE layers reuse mailboxes without any additional cross-GPU barrier.

\begin{figure}[t]
\centering
\includegraphics[width=\columnwidth]{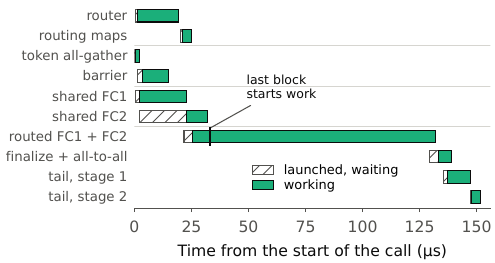}
\caption{Instrumented kernel lifetimes within one \dualcol{} MoE layer at 2048 tokens, measured on one of eight Blackwell GPUs (fused FC1 and FC2).
Each bar is split into setup and waiting (hatched) and active execution (solid); horizontal lines separate CUDA streams.
The vertical tick marks when the last CTA of the routed-expert kernel begins work.}
\label{fig:stamps}
\end{figure}

\textbf{Dynamic tile scheduling.}
The routed-expert kernel's CTAs start at different times because they can only be placed on SMs as the concurrently running kernels free them. At 2048 tokens (Figure~\ref{fig:stamps}), its first CTA starts at 25.7\,\textmu s, but its last starts only at 33.2\,\textmu s, just after the shared expert finishes at 31.9\,\textmu s and frees its SMs. If each CTA were statically assigned an equal share of work tiles, this 7.5\,\textmu s start skew would delay the kernel's completion and thus the critical path. Instead, we let CTAs pull tiles from the fused kernel's shared work queue, so early-starting CTAs process more tiles, late-starting CTAs process fewer, and all CTAs finish at roughly the same time.

\section{Evaluation}
\label{sec:eval}

We evaluate \dualcol{} at two levels: isolated MoE layer latency across batch sizes and precisions (\S\ref{sec:eval-block}), and end-to-end decode speed in vLLM (\S\ref{sec:eval-e2e}).

\subsection{MoE Layer Performance}
\label{sec:eval-block}

\textbf{Setup.}
We benchmark a complete HY4~\cite{hy4} MoE layer ($H = 6144, I = 2048$, 256 routed experts with top-8 routing) across eight NVIDIA Blackwell GPUs in one NVLink domain (Appendix~\ref{sec:app-setup}).
We compare \dualcol{} against EP (\megamoe{} from DeepGEMM's \texttt{nv\_dev} branch~\cite{deepgemm}) and classic TP (TensorRT-LLM~\cite{trtllm} NVFP4 kernels invoked through FlashInfer~\cite{flashinfer}, sharing \dualcol{}'s token all-gather, router, and shared-expert schedule).
All implementations execute the same MoE layer at identical precision and pass the same numerical checks against an FP64 reference.

\textbf{NVFP4 MoE latency.}
Figure~\ref{fig:headline} compares MoE latency from 8 to 65{,}536 tokens (total batch size across 8 GPUs) with NVFP4 weights and activations.
\dualcol{} achieves the lowest latency across the entire sweep.
At small to moderate batches ($M = 64$ to $2048$), \dualcol{} runs in 114.1 to 149.5\,\textmu s, outperforming EP (158.6 to 202.2\,\textmu s) by 1.3 to 1.4$\times$ and classic TP (140.4 to 248.1\,\textmu s) by 1.2 to 1.7$\times$.
At larger batches ($M = 4096$ to $8192$), \dualcol{} achieves 190.9 to 318.0\,\textmu s, which is 1.2 to 1.3$\times$ faster than EP (253.9 to 371.0\,\textmu s) and 2.0$\times$ faster than classic TP (373.4 to 638.8\,\textmu s).
Even at 65{,}536 tokens, where GEMMs dominate, \dualcol{} stays 1.06$\times$ faster than EP (2359 vs.\ 2503\,\textmu s) and 2.0$\times$ faster than classic TP (4733\,\textmu s).

\begin{table}[t]
\centering
\small
\setlength{\tabcolsep}{3.5pt}
\begin{tabular}{@{}rrrrrrr@{}}
\toprule
 & \multicolumn{3}{c}{Local baseline (\textmu s)} & \multicolumn{3}{c}{Exposed (\textmu s)} \\
\cmidrule(lr){2-4}\cmidrule(l){5-7}
Tokens & EP & Classic & DualCol & EP & Classic & DualCol \\
\midrule
8    & 87.1  & 63.9  & 60.5  & 15.7 & 0.9 & 3.5 \\
64   & 150.5 & 135.1 & 112.9 & 14.8 & 0.5 & 2.3 \\
512  & 167.4 & 169.8 & 129.7 & 9.4  & 2.9 & 0.7 \\
2048 & 198.5 & 245.6 & 148.4 & 11.4 & 1.5 & 1.7 \\
4096 & 255.3 & 372.2 & 188.8 & 25.0 & 1.5 & 4.9 \\
8192 & 373.6 & 635.7 & 313.5 & 41.0 & 4.8 & 11.4 \\
\bottomrule
\end{tabular}
\caption{Local-baseline latency and exposed communication latency (measured minus local baseline, computed before rounding) for EP (\megamoe{}), classic TP, and \dualcol{} on eight Blackwell GPUs (HY4 configuration, NVFP4 experts, measured separately from Figure~\ref{fig:headline}).}
\label{tab:decomp}
\end{table}

\textbf{Exposed communication breakdown.}
Table~\ref{tab:decomp} decomposes total MoE latency into local-baseline execution time and exposed communication (Appendix~\ref{sec:app-local}).
Between 2048 and 8192 tokens, \dualcol{} exposes only 1.7 to 11.4\,\textmu s of communication (1.1 to 3.5\% of MoE latency), compared with 11.4 to 41.0\,\textmu s (5.4 to 9.9\%) for EP, whose routing-dependent dispatch and combine transfers are harder to hide.
Classic TP also shows low exposed communication (1.5 to 4.8\,\textmu s), but its local compute is severely inflated by FC2's short contraction (245.6 to 635.7 vs.\ 148.4 to 313.5\,\textmu s).

\textbf{Sensitivity to activation precision.}
As analyzed in \S\ref{sec:precision}, raising activation precision to 8-bit MXFP8 increases \dualcol{}'s received volume from 12.4 to 21.7\,KB/token.
Nonetheless, \dualcol{} stays 1.04 to 1.24$\times$ faster than EP up to $\sim$3000 tokens (Figure~\ref{fig:headline8}, bottom), before EP leads by up to 1.4$\times$ at 65{,}536 tokens.

\subsection{End-to-End Decode Performance}
\label{sec:eval-e2e}

\begin{figure}[t]
\centering
\includegraphics[width=\columnwidth]{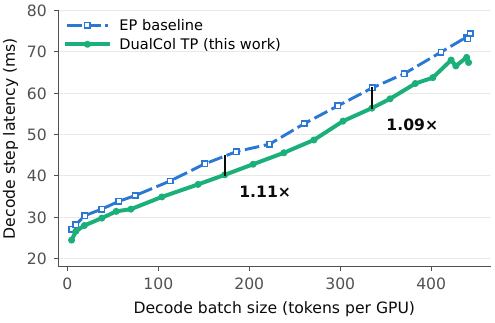}
\caption{End-to-end decode step latency versus decode batch size (tokens per GPU) for HY4 in vLLM on an 8-GPU Blackwell decode node (1P1D disaggregated serving, $\sim$110k-token real agent prompts, 4-token MTP speculative decoding).
Only the MoE layout changes between curves (\dualcol{} enabled versus EP baseline), and annotated factors show step latency speedup at matched batch sizes.}
\label{fig:decode-step}
\end{figure}

\textbf{Setup and workload.}
To evaluate end-to-end serving gains, we integrated \dualcol{} into vLLM serving HY4 in a disaggregated prefill-decode (1P1D) deployment on NVIDIA Blackwell GPUs. We hold all serving parameters fixed and toggle only the MoE layout on the decode node between the EP baseline (DP8/EP8) and \dualcol{}.
The workload consists of 16 real agent prompts with $\sim$110k-token contexts (109{,}176 to 110{,}723 tokens, mean 109{,}961) and 4-token multi-token prediction (MTP) speculative decoding (5 tokens per active request per step, mean accepted length $\sim$3.2 tokens).

\textbf{Decode step latency and throughput.}
Figure~\ref{fig:decode-step} plots end-to-end decode step latency across decode batch sizes from 5 to 441 tokens per GPU (38 to 3{,}529 total decode tokens across 8 GPUs).
\dualcol{} outperforms the EP baseline across the entire batch-size range, reducing decode step latency by 8.1\% on average and up to 10.1\% (1.11$\times$ speedup) at matched batch sizes, for example from 44.77 to 40.24\,ms at 173 tokens/GPU and from 61.24 to 56.39\,ms at 335 tokens/GPU.
This latency reduction yields up to 1.11$\times$ higher decode throughput at matched batch sizes and increases peak per-GPU generation throughput from 3{,}876 to 4{,}262 tokens/s (1.10$\times$) at $\sim$441 tokens/GPU.

\section{Discussion}
\label{sec:discussion}

\textbf{When to use \dualcol{}.}
\dualcol{} is well suited to MoE inference on moderate GPU counts with compact activations.
Under the HY4 configuration with FP4 weights and activations, it performs strongly across both small and medium batch sizes, allowing a single parallel layout to cover regimes traditionally split between TP and EP.
Moreover, because every GPU processes an identical share of every (token, expert) pair, \dualcol{} guarantees exact load balance regardless of routing (\S\ref{sec:layouts}), avoiding EP's need for runtime expert replication~\cite{fastermoe,megaflux,ultraep} and complex EPLB strategies.

\textbf{Numerical invariance.}
The outputs of \dualcol{} are independent of GPU count and collective reduction order~\cite{unimatch}.
In classic TP, each FC2 output element is accumulated across $N$ partial sums from different GPUs.
Because floating-point addition is non-associative~\cite{goldberg1991}, outputs vary with $N$ and the collective's reduction tree unless the reduction order is explicitly constrained~\cite{zhang2025tbik}.
In \dualcol{}, every dot product is accumulated completely on a single GPU and communication only concatenates finalized outputs.
Fixing the intra-kernel contraction order and the summation order across a token's $K$ experts therefore guarantees bit-identical routed outputs for any GPU count.
This property is directly valuable in reinforcement-learning post-training, where rollout generation and policy updates evaluate the same model under different parallel degrees, and small numerical discrepancies perturb token probability ratios~\cite{zhang2025tbik,yuan2025nondeterminism,unimatch}.

\textbf{Limitations.}
On isolated GEMMs, \dualcol{} achieves 76 to 100\% of EP throughput (\S\ref{sec:placement}).
At fixed NVLink bandwidth, the roofline threshold $P_\mathrm{max}$ below which the intermediate all-gather can be hidden scales as $1/(N-1)$ (\S\ref{sec:precision}), making \dualcol{} unsuitable for very large tensor-parallel degrees.
Intermediate transfer volume also grows with activation precision and the expert width ratio $I/H$~\cite{mixtral,gptoss} (Figure~\ref{fig:phase}), and with 8-bit activations EP outperforms \dualcol{} above $\sim$3000 tokens (\S\ref{sec:precision}).

\textbf{Extensions to other layouts and modules.}
Jointly scheduling kernels and transfers across an entire MoE layer is not specific to \dualcol{}.
In \dualcol{}, the largest savings come from overlapping work in different kernels, such as running the router concurrently with the token all-gather and shared expert. This suggests two natural extensions for EP:
\begin{enumerate}
\item \textbf{Co-scheduling across the MoE layer for EP.}
Replacing EP's routing-dependent dispatch with a token all-gather removes the dependency on the router, allowing the head transfer to overlap routing.
\item \textbf{Hybrid EP and \dualcol{}.}
Partitioning $N$ GPUs into groups that each hold a subset of experts and run \dualcol{} internally confines the intermediate all-gather to each group.
With eight GPUs in two groups of four, received volume drops to 9.2\,KB/token, lower than either layout alone (Appendix~\ref{sec:app-volume}, \S\ref{sec:precision}), at the cost of more irregular and harder communication overlap.
\end{enumerate}

\section{Related Work}
\label{sec:related}

\textbf{Computation-communication overlap.}
Prior systems overlap collectives with adjacent computation within a fixed parallel layout.
CoCoNet~\cite{coconet} exposes computation and communication as first-class language constructs for fused code generation, and T3~\cite{t3} leverages hardware support to fuse producers with subsequent collectives.
Centauri~\cite{centauri} partitions collectives across multiple granularities, TileLink~\cite{tilelink} generates overlapped kernels from tile-centric primitives, and TokenWeave~\cite{tokenweave} fuses TP all-reduce with subsequent normalization via switch multicast.
\dualcol{} employs similar low-level primitives, but alters the parallel layout to place its main transfer between two long GEMMs.

\textbf{Expert-parallel MoE and kernel fusion.}
Since GShard~\cite{gshard}, distributed MoE systems have predominantly assigned complete experts to devices, evolving from grouped GEMMs~\cite{megablocks}, fused single-GPU MoE kernels~\cite{vllmfusedmoe,flashinfer,trtllm}, and standalone collectives~\cite{deepep} toward fused compute-communication kernels.
FasterMoE~\cite{fastermoe} and Lancet~\cite{lancet} overlap EP all-to-all transfers with computation during training, while COMET~\cite{comet}, Cui et al.~\cite{tilesignalmoe}, FlashMoE~\cite{flashmoe}, and DeepGEMM's \megamoe{}~\cite{deepgemm,megamoe} overlap or fuse EP transfers with expert GEMMs.
ScMoE~\cite{scmoe} modifies the model architecture to remove transfer dependencies, and UniEP~\cite{uniep} searches fused kernel configurations for training.
To mitigate routing load imbalance, MegaFlux~\cite{megaflux} and UltraEP~\cite{ultraep} dynamically replicate hot experts and overlap the resulting weight transfers.
Persistent megakernels have also been explored across entire models on one GPU~\cite{hazynobubbles,mpk} and across TP ranks~\cite{hazytpmegakernel}.
Unlike EP systems keeping complete experts per GPU with boundary transfers, \dualcol{} changes the layout and co-schedules the full MoE layer.

\textbf{Tensor parallelism for MoE and layout selection.}
Tensor parallelism~\cite{megatron} is standard for attention and dense FFNs, and serving systems also apply it to MoE layers either standalone or combined with EP.
Megatron Core~\cite{moeparallelfolding} maps attention and MoE layers to distinct parallel groups, MegaScale-Infer~\cite{megascaleinfer} disaggregates them onto separate devices, MixServe~\cite{mixserve} selects TP or EP per MoE layer via a communication cost model, and Alpa~\cite{alpa} automates per-operator sharding plans.
Most closely related, Yang et al.~\cite{yang2026layout} study single-node TP for MoE inference with workload-dependent kernel layouts, while retaining classic TP's column-row partitioning and final reduction.
Whereas these systems optimize kernels or select among existing layouts, \dualcol{} partitions both the up- and down-projections along their output dimensions, replacing the cross-GPU reduction with an overlapped intermediate all-gather and a lightweight all-to-all.
Concurrently, Unimatch~\cite{unimatch} adopts the same column-column partitioning (Col+Col) for numerical invariance in RL post-training so rollout and training produce bit-identical outputs across parallel configurations, while overlapping the intermediate gather with GEMM execution.
This paper investigates the same layout for high-performance MoE inference and develops the kernel fusion and co-scheduling techniques required to realize its gains in practice.

\section{Conclusion}
\label{sec:conclusion}

We presented \dualcol{}, a tensor-parallel layout for MoE inference that partitions both the up- and down-projections along their output (column) dimensions. \dualcol{}'s performance rests on three design choices: keeping the full contraction dimension in the down-projection to sustain GEMM efficiency, placing communication where computation can hide it, and fusing and co-scheduling kernels across the entire MoE layer. Under the HY4 configuration with FP4 weights and activations, \dualcol{} accelerates the MoE layer by up to 1.4$\times$ over the reference EP implementation and up to 2.0$\times$ over classic TP, and improves end-to-end decode throughput by up to 1.11$\times$ over the same EP baseline. By combining TP's inherent load balance and regular communication pattern with the GEMM efficiency of EP, \dualcol{} bridges the traditional divide between TP and EP, making it a strong, practical alternative for modern MoE serving on moderate GPU counts.

{\small\raggedright\sloppy
\bibliographystyle{plain}
\bibliography{refs}
}

\appendix

\section{Measurement Setup}
\label{sec:app-setup}

\begin{table}[t]
\centering
\small
\begin{tabular}{@{}lr@{}}
\toprule
512\,MiB buffer copy primitive & Bandwidth (GB/s) \\
\midrule
Local copy (within one GPU) & 2925 \\
Peer write (all eight GPUs sending) & 699 \\
Peer read (all eight GPUs reading) & 662 \\
Multicast store (one sender) & 407 \\
Multicast store (all eight sending, per sender) & 90 \\
\bottomrule
\end{tabular}
\caption{Measured per-GPU copy bandwidth for a 512\,MiB buffer on eight Blackwell GPUs.}
\label{tab:bw}
\end{table}

\textbf{Hardware and workload.}
All MoE-layer benchmarks execute a complete MoE layer (router, routed experts, shared expert, and tail) on eight NVIDIA Blackwell GPUs within one NVLink switch domain.
We use the HY4~\cite{hy4} configuration: $H = 6144$, $I = 2048$, $E = 256$, $K = 8$, and one shared expert of intermediate dimension 2048.
Routed experts use NVFP4 weights and activations, while the shared expert uses 8-bit weights and activations.
Weights are synthetic and routing is approximately uniform: at 2048 tokens, all 256 experts are activated, and under EP the busiest GPU receives at most 4.4\% more pairs than the mean.
Results vary with model shape, precision, and GPU count.

\textbf{Baselines.}
The EP baseline uses DeepGEMM's \megamoe{} kernel (\texttt{nv\_dev} branch)~\cite{deepgemm} in its NVFP4 configuration, together with the branch's router and fused shared expert.
Classic TP implements the column-row layout of \S\ref{sec:layouts} using TensorRT-LLM~\cite{trtllm} NVFP4 kernels, sharing \dualcol{}'s token all-gather, router, and shared-expert schedule.
All three implementations evaluate the same MoE layer at the same precision, partition identical weights, and pass the same numerical accuracy checks against a double-precision reference.

\textbf{Timing methodology.}
MoE latency is measured inside a captured CUDA graph executing 4 warm-up calls, 16 timed calls, and 4 trailing untimed calls.
The graph is replayed once for warm-up and once for measurement, and we report mean elapsed time per timed call on the slowest GPU.
Run-to-run variation is $\sim$1\,\textmu s.
The three implementations were benchmarked on separate machines and software images, and we do not draw conclusions from EP at the smallest batch sizes, where EP is not typically deployed.

\textbf{Numerical verification.}
Every implementation is verified against an FP64 reference applying quantization at identical boundaries.
MoE outputs must stay within a relative $L_2$ error of $10^{-2}$ ($5 \times 10^{-5}$ for one auxiliary tail output), with at most 0.5\% of individual tokens exceeding $2 \times 10^{-2}$.
All timed revisions pass this check across eight weight/input seeds and batch sizes from 8 to 65{,}536 tokens, under both eager execution and CUDA graph replay.

\textbf{Software stack.}
\dualcol{} kernels are implemented in the CUTLASS CuTe DSL (v4.7.1) and run on CUDA 13.5 and PyTorch 2.14, using NCCL symmetric memory with NVLink switch multicast for cross-GPU buffers.
Isolated GEMM benchmarks (Appendix~\ref{sec:app-shapes}) invoke TensorRT-LLM kernels through FlashInfer 0.6.18.

\textbf{Kernel timelines.}
Figure~\ref{fig:timeline} records kernel lifetimes from the same CUDA graphs using per-kernel stream events.
Because launch-to-completion lifetimes include PDL wait time, they do not isolate active compute time.
To separate waiting from execution (Figure~\ref{fig:stamps}), an instrumented build of fused \dualcol{} records per-kernel timestamps for first-CTA entry, first- and last-CTA work start, and last-CTA exit, adding 1.6\% latency overhead while producing bit-identical outputs.

\textbf{Bandwidth measurements.}
Table~\ref{tab:bw} lists the measured copy rates used in \S\ref{sec:hiding}.
A local copy both reads and writes each byte, so 2.9\,TB/s corresponds to 5.9\,TB/s of HBM traffic, roughly $8\times$ NVLink bandwidth.
Nominal Blackwell specifications are 7.7\,TB/s HBM bandwidth and 1.8\,TB/s bidirectional NVLink bandwidth (0.9\,TB/s unidirectional).
With all eight GPUs multicasting at 90\,GB/s per sender, each GPU receives $7 \times 90 = 630$\,GB/s from peers.
Across all primitives with all eight GPUs active, per-GPU receive rate is 0.63 to 0.70\,TB/s, and we use 0.7\,TB/s as the link rate $B$ throughout our analysis.

\section{Implementation Notes}
\label{sec:app-impl}

\begin{table}[t]
\centering
\small
\setlength{\tabcolsep}{4pt}
\begin{tabular}{@{}rrrrrr@{}}
\toprule
 & \multicolumn{2}{c}{FC1} & \multicolumn{3}{c}{FC2} \\
\cmidrule(lr){2-3}\cmidrule(l){4-6}
Tokens per expert & EP & TP & EP & \dualcol{} & Classic TP \\
\midrule
64   & 1131 & 0.73 & 997  & 0.73 & 0.45 \\
256  & 3070 & 0.81 & 2751 & 0.80 & 0.25 \\
512  & 3130 & 0.89 & 3020 & 0.90 & 0.24 \\
1024 & 3119 & 0.89 & 3033 & 0.95 & 0.25 \\
2048 & 3071 & 0.83 & 2986 & 0.93 & 0.26 \\
\bottomrule
\end{tabular}
\caption{Per-GPU grouped GEMM throughput with 8-bit activations (MXFP8) and 4-bit weights (MXFP4) using DeepGEMM on one Blackwell GPU (HY4 configuration, $N = 8$, 256-row blocks).
EP is reported in TFLOP/s, and TP layouts are reported relative to EP.}
\label{tab:shapes-a8}
\end{table}

Our primary \dualcol{} implementation fuses FC1 and FC2 into a single persistent kernel (Figure~\ref{fig:compose}).

\textbf{SM partitions and tiling.}
For batches of 96 or more tokens, the router green context receives 64 SMs (80 at 65{,}536 tokens), with the remaining SMs assigned to the token all-gather and shared expert.
The routed kernel launches one CTA per SM across the full GPU.
Each tile covers 128 rows of one expert, switching to 192 rows for batches of 3584 to 5120 tokens (where average expert load is 112 to 160 rows, avoiding a partially filled second 128-row tile).
At two or more tiles per expert, each work item pairs two tiles of the same expert to reuse loaded weights across both.

\textbf{Routing.}
For batches of at least 16 tokens fitting in a single router launch (e.g., 2048 tokens), the router immediately multicasts one packet per selected expert (expert index and routing weight) to a Lamport mailbox on every GPU as each token finishes ranking.
A separate kernel issues packets for smaller or multi-launch batches, and a second local kernel aggregates all packets to construct identical routing maps on every GPU without exchanging row counts.

\textbf{Intermediate transfer.}
The FC1 epilogue applies the gated activation, quantizes to NVFP4, and writes outputs directly to the multicast address.
Because store overhead scales with transaction count, writing each 1-byte block scale separately congests NVLink.
Instead, the four scales produced per token are coalesced into a single 4-byte store.
After issuing its stores, each CTA increments a per-group counter, and the CTA completing the group writes the call index to a flag slot on all GPUs.
In FC2, only activation-loading warps wait until all GPUs' slots reach the current call index, allowing weight-loading warps to proceed concurrently.

\textbf{Correctness invariants.}
The fused MoE implementation relies on six invariants:
(i) Because FC2 tiles wait on FC1 tiles across all GPUs, the routed kernel grid never exceeds maximum resident concurrency (at most one CTA per SM), avoiding deadlock from unscheduled CTAs, while late-arriving CTAs are handled by (ii) and (iii).
(ii) Every GPU dispatches all FC1 tiles before any FC2 tile, ensuring no FC1 tile is blocked behind a waiting FC2 CTA.
(iii) Every tile, including a CTA's first, is pulled dynamically from the shared queue so late-starting CTAs hold no dependencies.
(iv) Synchronization flags store monotonically increasing call indices compared with $\geq$, preventing stale-flag reuse across calls.
(v) Lamport mailboxes rotate across three buffers, with readers resetting sentinels after consumption.
(vi) Cross-GPU flags use system-scope release/acquire memory ordering.

\section{GEMM Microbenchmark Details}
\label{sec:app-shapes}

\begin{table}[t]
\centering
\small
\setlength{\tabcolsep}{3pt}
\begin{tabular}{@{}lccc@{}}
\toprule
 & Head & Body & Tail \\
\midrule
EP         & $\frac{K(N-1)}{N^2} H$ & -- & $\frac{K(N-1)}{N^2} H$ \\[2pt]
Classic TP & $\frac{N-1}{N} H$ & -- & $\frac{N-1}{N} H$ \\[2pt]
\dualcol{} & $\frac{N-1}{N} H$ & $\frac{N-1}{N} K I$ & $\frac{N-1}{N^2} H$ \\
\bottomrule
\end{tabular}
\caption{Elements received per GPU per token by transfer stage under balanced routing (excluding metadata and padding).
EP follows \megamoe{} without token deduplication.
Head and body elements are quantized activations with block scales (0.5625 bytes/value for NVFP4, 1.03125 for MXFP8), and tail elements are 2-byte outputs.}
\label{tab:volume}
\end{table}

For Figure~\ref{fig:kernels}, we benchmark isolated per-GPU grouped GEMMs on one Blackwell GPU under the HY4 configuration.
EP executes 32 groups per projection: FC1 ($r \times 6144 \to 4096$) and FC2 ($r \times 2048 \to 6144$).
Both TP layouts execute 256 groups per projection: FC1 ($r \times 6144 \to 512$), while FC2 is ($r \times 256 \to 6144$) in classic TP and ($r \times 2048 \to 768$) in \dualcol{}.
We sweep balanced expert load $r$ from 2 to 2048 tokens per expert using TensorRT-LLM BF16-output NVFP4 batched GEMM kernels via FlashInfer (GEMM only, without activation or requantization).
Each point is timed at maximum clock without power capping, reporting the median (two independent passes agree within 1.4\%).

Two kernel properties shape the plotted curves.
First, for each $r$, we sweep tile heights from 8 to 256 rows and report the fastest configuration.
Second, because kernels execute whole tiles, latency jumps by 1.2 to 1.5$\times$ whenever $r$ crosses a tile boundary (e.g., 256 to 288 rows), producing a sawtooth across all 71 measured $r$ values.
Figure~\ref{fig:kernels} plots every measured point up to $r = 128$ and full-tile multiples above $128$ (multiples of 256, or 128 for classic TP's FC2, whose fastest tile height is 128) connected by straight segments without smoothing.
DeepGEMM's 4-bit grouped GEMM (16 to 256 row blocks) exhibits the same step behavior and layout order.

\textbf{8-bit activations.}
Table~\ref{tab:shapes-a8} repeats the comparison for MXFP8 activations with MXFP4 weights (\S\ref{sec:precision}) using DeepGEMM grouped GEMM (256-row blocks).
Throughput saturates near 3100\,TFLOP/s, roughly half the 4-bit rate, while preserving layout ordering: for $r \ge 256$, TP reaches 81 to 89\% of EP in FC1, \dualcol{} reaches 80 to 95\% in FC2, and classic TP drops to $\sim$25\% in FC2.
With block height fixed at 256 rows, low-load convergence is not shown.

\section{Local Baseline Construction}
\label{sec:app-local}

We construct each layout's local baseline (\S\ref{sec:hiding}) via pointer substitution.
Multicast buffers map to local memory, and peer-address tables alias remote destinations to the sender's own wait slots.
Inputs normally supplied by peers (tokens and routing metadata) are captured from a real run and provided locally so no GPU stalls on another, while verifying that routing, expert row counts, and tile counts match exactly.
Because all memory operations remain local, the difference between real and local-baseline latency captures unhidden link time, cross-GPU wait stalls, and compute slowdown from concurrent transfers.
The \megamoe{} local baseline requires three small auxiliary copies per call (measured at 0.7 to 2.4\,\textmu s in a real-pointer control).
Table~\ref{tab:decomp} reports local-baseline and exposed latencies across all three layouts.

\section{Received Communication Volume}
\label{sec:app-volume}

Table~\ref{tab:volume} summarizes elements received per GPU per token.
In un-deduplicated EP (\megamoe{}), each of the $MK$ (token, expert) pairs travels to its expert's GPU and back.
Since each GPU owns $1/N$ of experts and tokens and $(N-1)/N$ of pairs are remote, each GPU receives $K(N-1)/N^2$ rows of width $H$ per token in each direction.
In both TP layouts, every GPU receives input tokens from the other $N - 1$ GPUs.
Classic TP additionally receives $N - 1$ partial output rows of width $H$ per local token during reduce-scatter.
\dualcol{} instead receives $I(N-1)/N$ intermediate values per pair during the intermediate all-gather and $N - 1$ slices of width $H/N$ per local token during the final all-to-all.

With $a$ bytes per activation element and $o$ bytes per output element, EP receives fewer bytes than classic TP whenever $N > K$.
\dualcol{} receives fewer bytes than classic TP when $I/H < o(1 - 1/N)/(Ka)$, and fewer than EP when $I/H < \bigl((K(a+o) - o)/N - a\bigr)/(Ka)$.
Figures~\ref{fig:phase} and~\ref{fig:phase8} plot these regions for $K = 8$, $o = 2$, and $a = 0.5625$ (NVFP4) or $a = 1.03125$ (MXFP8).

For a hybrid layout partitioning $N$ GPUs into $G$ groups of $T = N/G$ GPUs (each group owning $E/G$ experts and running \dualcol{} internally), tokens are all-gathered globally, each GPU sums outputs of its local experts before sending its $H/N$ slice, and the token's originating GPU sums across the $G$ groups.
Each GPU then receives $\frac{N-1}{N} H$ head elements, $\frac{K}{G}\frac{T-1}{T} I$ body elements, and $\frac{(N-1)G}{N^2} H$ tail elements, yielding 3.0, 3.5, and 2.7\,KB per token (9.2\,KB total) for $G = 2$, $T = 4$ with NVFP4 activations.

\section{Roofline Bound on Overlap}
\label{sec:app-roofline}

For one GPU and a batch of $M$ tokens, the intermediate all-gather delivers $MK$ rows of $I(N-1)/N$ elements from peer GPUs, totaling $MKI\,a\,(N-1)/N$ bytes (where $a$ includes block scales).
At NVLink receive bandwidth $B$, transfer time is $T_\text{link} = MKI\,a\,(N-1)/(NB)$.
Counting one multiply-add as two FLOPs, FC1 and FC2 perform $4MKHI/N$ and $2MKHI/N$ FLOPs on the same GPU, taking $T_\text{comp} = 6MKHI/(NP)$ at aggregate throughput $P$.
Full overlap requires $T_\text{link} \leq T_\text{comp}$, which simplifies to $P \leq P_\mathrm{max} = 6HB/((N-1)a)$.
This bound ignores head and tail transfers, pipeline fill and drain on boundary tiles, and transfer contention, characterizing the theoretical ceiling rather than exposed latency.

\end{document}